\documentclass[sigconf,screen]{acmart}

\usepackage{xcolor}
\usepackage{tabularx}
\usepackage{array}
\newcolumntype{Y}{>{\raggedright\arraybackslash}X}
\microtypesetup{expansion=false}

\usepackage{xcolor}
\definecolor{bordergray}{HTML}{D3D3D3}
\usepackage{graphicx}

\definecolor{sesspurple}{RGB}{123,44,191}
\definecolor{sessorange}{RGB}{204,85,0}
\definecolor{sessgreen}{RGB}{0,128,0}
\definecolor{sessskyblue}{RGB}{0,133,199}

\newcommand{\spair}[2]{\textcolor{sesspurple}{\textbf{#1}}-\textcolor{sessorange}{\textbf{#2}}}
\newcommand{\sid}[1]{\textcolor{sesspurple}{\textbf{#1}}}
\newcommand{\pid}[1]{\textcolor{sessorange}{\textbf{#1}}}

\setcopyright{none}
\renewcommand\footnotetextcopyrightpermission[1]{}
\AtBeginDocument{\pagestyle{plain}} %

\begin{document}

\title[A Design Probe for Consequential Science Communication]{When Interpretation Is Not Enough: A Design Probe for Consequential Science Communication}

\author{Avina Nakarmi}
\affiliation{
  \institution{New Jersey Institute of Technology}
  \city{Newark}
  \state{NJ}
  \country{USA}
}
\author{Xiao Du}
\affiliation{
  \institution{New Jersey Institute of Technology}
  \city{Newark}
  \state{NJ}
  \country{USA}
}
\author{Dipti Reddy}
\affiliation{
  \institution{New Jersey Institute of Technology}
  \city{Newark}
  \state{NJ}
  \country{USA}
}
\author{Anthony Diaz}
\affiliation{
  \institution{Newark Water Coalition}
  \city{Newark}
  \state{NJ}
  \country{USA}
}
\author{Neil M Maher}
\affiliation{
  \institution{New Jersey Institute of Technology}
  \city{Newark}
  \state{NJ}
  \country{USA}
}
\author{Alisha Pradhan}
\affiliation{
  \institution{New Jersey Institute of Technology}
  \city{Newark}
  \state{NJ}
  \country{USA}
}
\author{Aritra Dasgupta}
\affiliation{
  \institution{New Jersey Institute of Technology}
  \city{Newark}
  \state{NJ}
  \country{USA}
}

\begin{abstract}

Consequential science communication reaches people in ongoing crises, yet understanding a result may not answer what it establishes about their own household: a cross-scale evidential reach that has received less attention. Through a multistage study, we developed a lead-in-water design probe with the Newark Water Coalition, a New Jersey water organization. A formative survey of ninety residents, followed by two focus groups with seven of them, motivated the central construct of this paper, which we call situated reconciliation, a socially supported form of cross-scale evidential judgment. In making that judgment, residents assess whether evidence produced for a city, a sample, or a neighborhood can warrant a conclusion about their own household. Seventeen residents from the surveyed households, none of whom took part in the focus groups, then participated in facilitated group discussions based on lead-in-water test data from 100 households. We analyze how a question-led probe and facilitated discussion helped residents make, contest, or refuse such inferences, and from these episodes we derive evidential reach as a design requirement for communicating what evidence covers and what it leaves open, rather than a solved encoding. These discussions show how reconciliation reached varied, legitimate endpoints and how participants' possible responses were bounded by affordability, housing arrangements, and control over infrastructure.
\end{abstract}



\maketitle

\section{Introduction}

Consider a resident living through a local water crisis. The city's annual report states that its sampled, system-level results met the federal action level, yet she asks a different question: what does that mean for the water at her tap? Consequential scientific results on water, housing, or health increasingly reach the people they describe, yet an understandable result is not the same as a result a person can use. Citizen science often emphasizes residents producing observations that are shared with researchers and public agencies \cite{bonney2009}. We examine a complementary configuration: residents reasoning with official and community-generated evidence already in circulation, deciding what it can establish about their homes and when more evidence is needed. Through an interdisciplinary partnership with the Newark Water Coalition, a community-centered water organization, we conducted a community survey and home water testing in Newark, New Jersey, complementing the city's aggregate reporting with de-identified local test results.

People living through such crises often bring pointed questions of their own, shaped by household responsibilities and by prior experience with data and institutions \cite{peck2019}. The design challenge, then, is not to attract attention but to support those questions without making the evidence harder to reason with. Norman's gulf of evaluation describes the work of perceiving and interpreting a represented state and evaluating it against a goal \cite{norman1986}; sensemaking widens the lens to the iterative work of gathering, organizing, comparing, and revising evidence to answer a question \cite{russell1993,pirollicard2005,klein2007}. Our findings identify a specific form of this work. Residents judged whether evidence reported at city, scientific, and local scales could support a conclusion about their own home, and we call that judgment \emph{situated reconciliation}. The construct specializes Klein's data--frame model of sensemaking \cite{klein2007} to settings where an understandable result still leaves open whether evidence at one scale reaches a particular home. Reconciliation could produce reassurance, a qualified conclusion, a request for more evidence, continued uncertainty, or a refusal to infer at all. The access-cost taxonomy helps us examine the effort involved in entering and reasoning with the material \cite{schulze2025}, and the capability approach explains why developing a possible response does not, in itself, provide the resources or authority required to pursue it \cite{sen1999}.

Our setting is the city of Newark in New Jersey that has lived through a prolonged lead-in-drinking-water crisis. Elevated lead, traced largely to aging service lines, prompted a multi-year municipal response, a service-line replacement program, distribution of filters and bottled water, and public testing notices, alongside persistent distrust of official reporting. Residents drew on this history, reasoning about current evidence against a remembered past of contested numbers and partial remediation. 

\begin{figure*}[t]
  \centering
  \includegraphics[width=\linewidth]{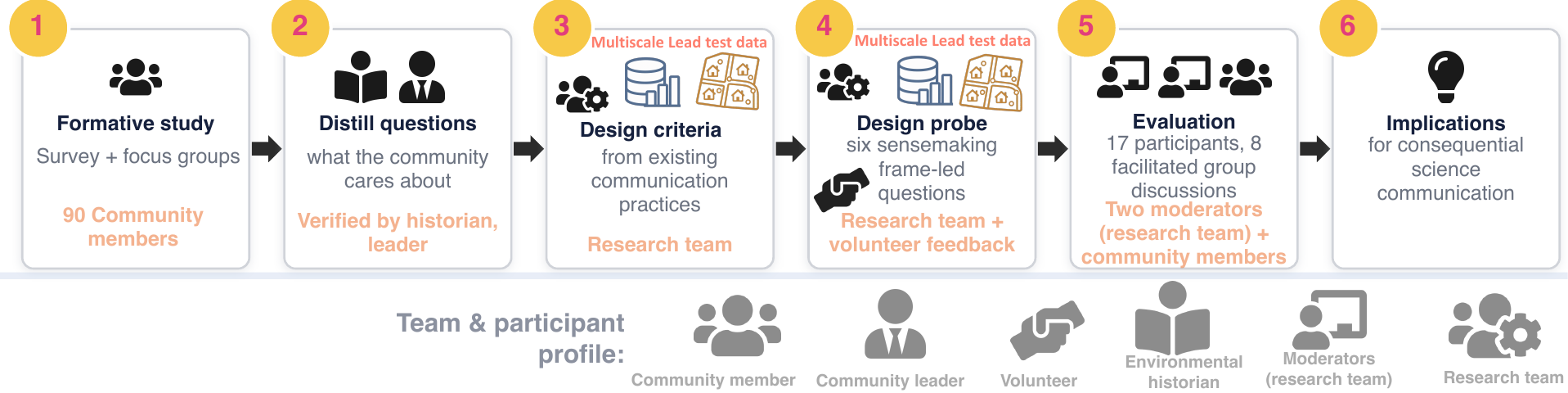}
  \caption{\textbf{A staged, collaborative study.} The work moved through six stages: a formative survey and focus groups established residents' concerns; an environmental historian and the community leader verified the questions; the research team designed the criteria and probe; and seventeen residents evaluated it. The research team held design authority; volunteers, the historian, and the leader provided feedback at the marked stages.}
  \Description{A horizontal six-stage flow, left to right, each stage a numbered box with an actor line beneath it. Stage 1, formative study: survey and focus groups, 90 community members. Stage 2, distill questions: what the community cares about, verified by the environmental historian and community leader. Stage 3, design criteria from existing communication practices, research team. Stage 4, design probe of six frame-led questions, research team with leader and volunteer feedback. Stage 5, evaluation: 17 participants across 8 facilitated group discussions, two research-team moderators with community members. Stage 6, implications for consequential science communication. A legend below identifies the icons for community member, community leader, volunteer, environmental historian, moderators, and research team.}
  \label{fig:method}
\end{figure*}

Across the multi-year partnership (Figure~\ref{fig:method}), a formative survey of 90 residents and two focus groups surfaced recurring questions, which an environmental historian and a community leader~(both co-authors) verified against the area's history of lead contamination and municipal response. The organization's home testing contributed the {100} household data points used to build the probe, and 17 residents evaluated it in later facilitated group discussions. The resulting probe organizes six resident questions into question-led messages, placing official reporting, scientific explanation, and de-identified local test observations in relation to one another, while preserving the distinction between local context and evidence sufficient to characterize a particular household \cite{loewenstein1994}. We designed the probe as an artifact, not a system we propose, and studied how its supports were adopted within a facilitated arrangement of moderators, an interpreter, organizers, and peers, rather than through the interface alone.

In the evaluative stage, seventeen residents worked through the probe in facilitated group discussions. Their sensemaking took the form of situated reconciliation, with moderators and peers contributing explanations and situated knowledge, and they developed conditional response plans whose feasibility was shaped by affordability, housing arrangements, and control over infrastructure. We report reasoning, stated intentions, and perceived feasibility during the sessions, not subsequent behavior.

We contribute: (1) an empirical account of situated reconciliation, the judgment of whether evidence produced at one scale warrants a conclusion about a consequential situation at another; (2) an analysis of how a question-led probe and facilitated discussion supported residents in making, contesting, or refusing such inferences; and (3) design implications for communicating evidential reach within a facilitated communicative arrangement, alongside the social and institutional conditions that shape possible responses. In this study, the situated referent was the household: city-, ward-, or sample-level evidence did not by itself establish a conclusion about a particular home. Our account addresses the resulting mismatch between the scale of the evidence and the scale of the home: it names the judgment residents make about that mismatch, states the conditions under which they make it, and uses the frames to show where evidence communication reaches a situated question and where it stops.
\section{Methodology}\label{sec:method}
We conducted a staged study through a multi-year partnership~\cite{daepp2023} with the Newark Water Coalition, a community-centered water organization in Newark, New Jersey, a city affected by a prolonged lead-in-drinking-water crisis. The organization serves a predominantly low-income, racially and ethnically diverse community that has borne a disproportionate share of the local environmental-health burden. By the community leader's estimate, about half of this community lacks reliable cell-phone access, so the organization communicates mainly through paper flyers, door-to-door visits, and word of mouth. Formative survey, testing, and focus-group work identified residents' priorities and recurring questions, which informed the probe design, combining documented community concerns with feedback from volunteers, prior research, and the team's design judgment (Figure~\ref{fig:method}). 

\noindent\textbf{Team roles and responsibilities.} The community organization conducted the door-to-door household testing and supplied the results, convened the volunteer design sessions, hosted the group discussions, and provided Spanish-language interpretation during the sessions; a translator from a separate organization reviewed the translated content beforehand. Two organization volunteers, one of whom works on its mobile lead-testing unit, helped decide which information the community needed and in what order, adjusted lower-level design choices such as color and wording, and helped recruit and schedule participants. The research team created and implemented the candidate designs and moderated the sessions, walking participants through the interface and explaining unfamiliar technical terms. An environmental historian, who led the collaboration and is a co-author, and the community leader reviewed the formative questions for historical and local accuracy before the design phase; the community leader also reviewed the messages for scientific accuracy and local relevance before the group discussions.

The New Jersey Institute of Technology IRB approved all stages of the study. The formative survey and two focus groups gathered feedback on early prototypes built only from publicly available information, and the organization's home testing with water-quality experts contributed the {100} household data points used to build the probe. Seventeen residents then evaluated the probe across the eight facilitated group discussions reported here. We ran the sessions in English and Spanish, and provided consent materials in English, Spanish, and Portuguese.

\noindent\textbf{Design authority, compensation, and data.} The research team made the final design decisions, after seeking feedback from the two organization volunteers and the community leader, a co-author of this paper. Because the team retained authority, we describe the material as designed with volunteer and community-leader input, not as co-designed on equal terms. The volunteers were compensated for their time through the Newark Water Coalition. Under the funded project, the Newark Water Coalition and the New Jersey Institute of Technology jointly own the survey, testing, and transcript data. Three members of the research team carried out the coding, and the volunteers did not take part in the analysis.

\par
\noindent\textbf{Study object and analytic orientation.}
We evaluated the probe in facilitated group discussions because interpretation in this setting extended beyond an isolated reader--display interaction. We therefore treat the empirical object as the facilitated communicative arrangement \cite{ackerman2000} and distinguish participants' cross-scale evidential judgments from their assessments of whether a response was feasible. 
The feasibility of a response may depend on resources, authority, eligibility, and control over infrastructure, not on information alone. We draw this argument from the capability approach and from critiques of information- and decision-centered design \cite{sen1999,brynjarsdottir2012,oral2023}. This dependence is also visible in community environmental-sensing and civic-technology research, where making data available did not by itself make action feasible \cite{aoki2009,hsu2017,dickinson2019,daepp2023}.

\par
\begin{figure}[t]
  \centering
  \includegraphics[width=\columnwidth]{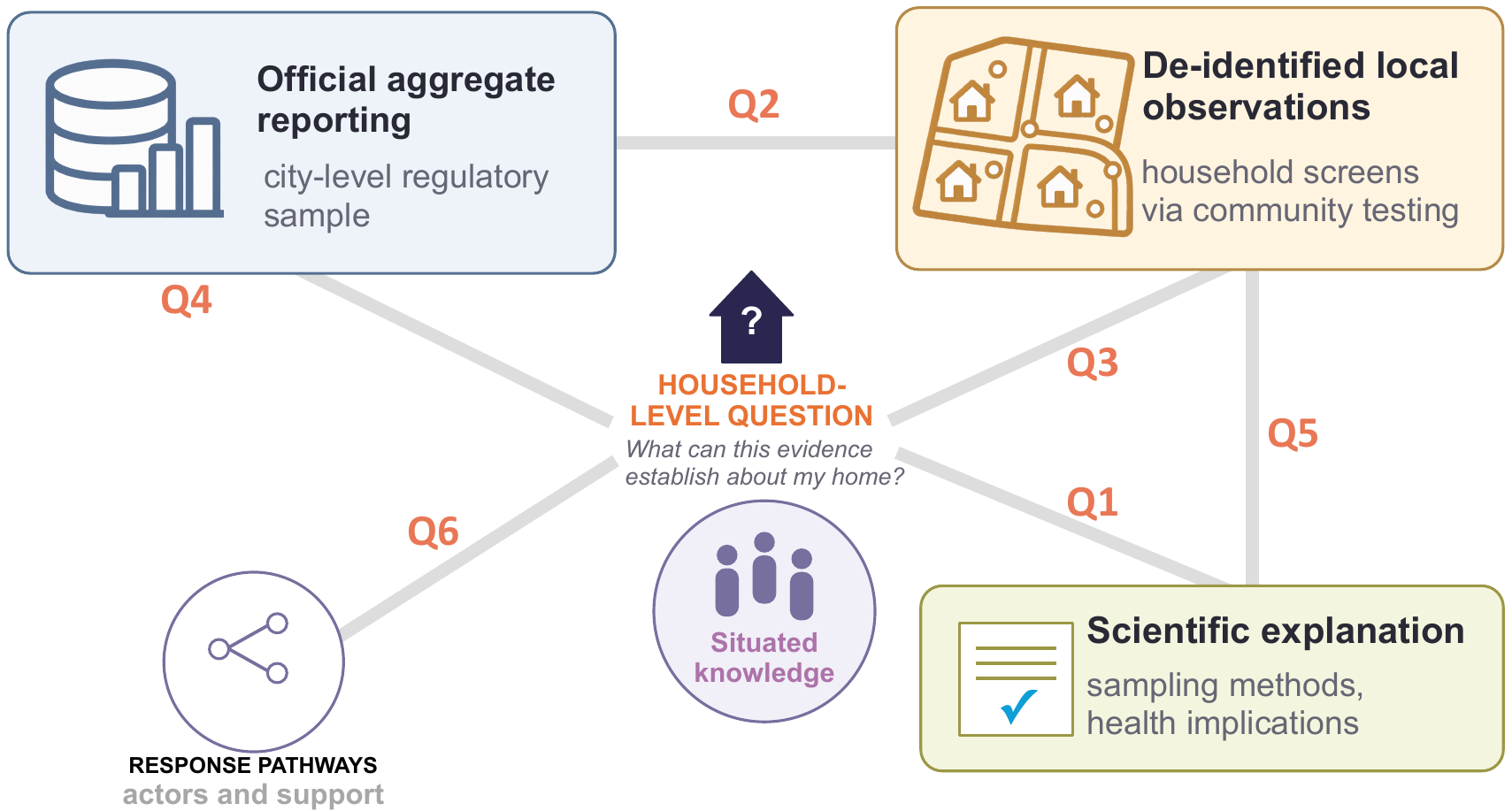}
  \caption{\textbf{Evidence configuration for situated reconciliation in the probe.} The question cues were derived from the formative study and instantiated five sensemaking frames: Health (Q1), Awareness (Q2--Q3), Historical Context (Q4), Causality (Q5), and Effect and Action (Q6). They connected residents' household-level questions and situated knowledge with official aggregate reporting, de-identified local observations, scientific explanation, and possible response pathways. The edges show question-led relations made available by the probe, not a workflow or an empirical model of participants' reasoning. Scientific explanation served as connective material rather than an equivalent evidence source. Local observations appeared at coarse spatial resolution without address labels; zoom was restricted, and hover revealed a test value without identifying a household. The probe therefore provided local context, not an address-level lookup or household diagnosis.}
  \Description{A diagram arranging four labeled elements around a central household-level question that reads, "what can this evidence establish about my home?", drawn as an upward arrow with a question mark above a "situated knowledge" node. Official aggregate reporting (city-level regulatory sample) sits at upper left, de-identified local observations (household screens via community testing) at upper right, and a scientific-explanation panel (sampling methods, health implications) with a response-pathways node at lower right and left. Grey edges labeled Q1 through Q6 connect the central question to these elements, showing the six question-led relations the probe made available rather than an ordered sequence of steps.}
  \vspace{-4mm}
  \label{fig:evconfig}
\end{figure}

\noindent\textbf{The evidence residents reasoned about.}
\textit{Situated reconciliation}, the resident work we study, adapts Klein's data--frame model of sensemaking \cite{klein2007}: in a setting where making evidence available does not ensure people can make sense of it, residents question and re-relate evidence produced at mismatched scales to judge what it establishes about their own household. Its constitutive elements are (1) a situated referent such as a household, (2) a mismatch between the evidence's scale or scope and that referent, and (3) a judgment of warrant. The judgment does not require agreement, because a resident who disagrees with the group or declines to draw an inference has still assessed warrant. Collaboration, trust, and later action may accompany reconciliation but do not define it; reconciliation can be individual and ends once warrant has been assessed. We use \emph{situated reconciliation} for this judgment and \emph{evidential reach} for the property it assesses. The probe placed official aggregate reporting, de-identified local test observations, and residents' situated knowledge in relation to one another (Figure~\ref{fig:evconfig}). Scientific explanation of sampling, lead pathways, and health effects served as connective content, not as a fourth equivalent source. The local observations were de-identified and shown without street addresses, so the display supported questions about local variation without functioning as an address-level lookup. These materials differ in provenance, scale, and evidentiary status, and we do not treat them as scientifically equivalent. Our analysis examines how residents related official and local evidence to their household concerns, including when they concluded that further household-specific evidence was needed.

\par

\noindent\textbf{Question-led design probe.}
The probe organized six questions derived from the formative study as routes through the evidence configuration (Table~\ref{tab:messages}).

 We used a pre-decision-cost taxonomy as a sensitizing design and analytic lens, not a one-to-one mapping between questions and fixed costs \cite{schulze2025}. In analysis we attended, in particular, to how residents assessed a result's evidential reach for a household-level conclusion.

\par
\noindent\textbf{Layouts as design provocations.}
Each question appeared in two layouts (shown in Figures~\ref{fig:guided-view} and~\ref{fig:newspaper-layout}), with layout order alternated across sessions: a guided layout that disclosed one question at a time and a co-present newspaper layout that showed all six messages together. We used these layouts as design provocations rather than as conditions in an effectiveness comparison. The layouts made the possible tensions between paced reading and cross-source comparison visible; we interpret participants' responses through situated discussion rather than claiming that either layout enabled reconciliation more effectively.

\par
\noindent\textbf{Participants and sessions.}
The empirical study involved seventeen residents across eight facilitated group discussions (\sid{S01}--\sid{S08}): seven groups of two and one of three (thirteen women and four men). We kept the groups small to support facilitated discussion. Working through the community organization, we recruited adult residents of the city; participation was voluntary, and prior home testing was not required. Each participant received \$30 for the discussion session. The organization's household testing is screening-grade, not diagnostic, and by default it does not return individual results. Results remain available to residents on request, elevated screens are sent for certified laboratory testing, and the organization, not the research team, acts on them. The probe showed de-identified, geographically grouped observations, not individual homes, so no participant could read a value for their own address even if their home had been tested. All seventeen reasoned from local observations without a personal number, regardless of their own testing status, as the probe was designed to support. Participants gave written consent and were recorded by audio and screen only, without video and with identifying information redacted. Participants discussed the material together on a shared screen; a second researcher recorded the order in which they examined the questions, and the two moderators logged salient behavior in a post-session debrief. We attributed remarks to speakers where possible and treated group exchanges as part of the setting through which interpretation occurred, rather than as independent individual interactions involving the infographics.

\section{Related Work}

We draw on research on communicating consequential scientific results, situated interpretation in visualization, and human-data interaction accounts of capability and structural responsibility. These threads show that evidence is interpreted through lived and institutional contexts, and that making information available does not, in itself, make action feasible. Our question is more focused: \textit{how residents judge whether evidence produced on different scales can warrant a conclusion about their own household}.

\subsection{Communicating consequential results}

Citizen-science research has examined how resident observations travel to researchers and public agencies \cite{bonney2009}; we examine the complementary problem of how residents reason with official, scientific, and community-generated results already in circulation. Communicative and narrative visualization offers techniques to explain scientific results to public audiences \cite{segel2010,hullman2011}, while personal and relatable visualizations seek to connect data with people's identities, experiences and daily lives \cite{morais2021,peck2019}. Such approaches can make a result accessible and personally significant, but accessibility and significance do not establish whether a result produced for a city, ward, or sample warrants a conclusion about a single household. We study that judgment of warrant.

Environmental health report-back research comes closest to addressing this problem. It shows that people make sense of a personal exposure result not as a bare number but through embodied experience, community context, lay knowledge, and trust \cite{adams2011disentangling}. Report-back systems accordingly communicate not only what was found, but its likely sources, health implications, and available actions \cite{derbi}. We build on this work by examining, in depth, the judgment it leaves in the background: whether evidence produced at one scale, through a particular method and institution, warrants a conclusion at the scale of a resident's home. Our account surfaces the nature and the limits of this \emph{evidential reach}.

A resident may accept that a citywide statistic is accurate while questioning whether its sampling coverage establishes anything about their tap. This judgment of reach differs from source trust, which concerns a communicator's perceived credibility and expertise \cite{hocevar2017,chau2023trustedmessengers}.

\subsection{Situated interpretation in visualization}

Visualization-literacy research examines whether readers can decode graphical encodings and extract the information they contain \cite{boy2014,lee2017}. This competence is necessary and, in our sessions, largely present: residents read the displayed values. The difficulty we study begins after that, because readable values do not answer the question that brought a person to the representation. More broadly, sensemaking research treats interpretation as iterative work of organizing evidence, revising explanatory frames, and answering situated questions \cite{russell1993,pirollicard2005,klein2007}. This describes what we observed once values became readable: residents compared heterogeneous evidence, questioned its coverage and methods, and qualified what it could establish about their homes. Where literacy frameworks locate the difficulty in the reader's decoding skills, we locate it in the relationship among evidence, scale, and the conditions of action, a difficulty that a fully "literate" reader still faces.

Interpretation is also not confined to an individual reader or a display. Collaborative and community-oriented visualization research shows how people make meaning through shared evidence, discussion, organizers, meetings, and institutional processes \cite{mahyartory2014,communitycrit,communityclick,communitypulse}. Critical visualization research further shows that representations embed assumptions about what counts as evidence, whose knowledge matters, and which institutions hold authority \cite{berretmunzner2022,correll2022}. We build on these accounts to study a facilitated communicative arrangement, not a single reader at an interface, in which residents bring citywide statistics, scientific explanations, de-identified local observations, and lived knowledge into relation. Within collaborative sensemaking, which coordinates attention, knowledge, and shared interpretation, situated reconciliation names a narrower judgment: a resident's assessment of a result's evidential reach when the referent is a consequential situation such as their own household.

We also use a pre-decision-cost taxonomy as a sensitizing lens: it distinguishes the work of entering a problem, forming a workable representation, and evaluating how to proceed \cite{schulze2025}, and helps us examine where the probe reduced, introduced, or left interpretive work unresolved. Our design rationale and analytic use of it are described in later sections.
\section{Formative Study}
\label{sec:formative}

We designed a formative study to understand residents' questions and concerns about the water quality crisis and the information and perspectives they need to make sense of it. We conducted a New Jersey Institute of Technology IRB-approved, 50-item community survey of 90 residents, combining closed-ended items for quantitative analysis with open-ended responses, and held two focus groups ($ES01$ and $ES02$) with seven of those residents ($EP1$--$EP7$). Community volunteers collected the surveys in person. Of the 90 respondents, 64 were women, and 26 were men; 43 identified as Black or African American and 42 as Hispanic or Latino, with a few reporting White, more than one category, or another identity; and 74 reported annual household incomes below \$25{,}000, reflecting the low-income, environmentally overburdened community the organization serves. Survey and focus-group participants provided informed consent before participating, and the focus groups were audio-recorded and transcribed, with identifying information redacted. Participants were compensated \$50 for survey and focus group participation. The seventeen residents in the later facilitated discussions did not take part in the focus groups; they were drawn from the survey respondents, and we did not condition their recruitment on whether a household had been tested. The survey established residents' concerns, the gaps in their knowledge, and the breadth of what they wanted to understand; the focus groups showed how they reasoned once public information was presented. These findings shaped the design requirements the probe had to meet.

\subsection{Key insights}

Our key insight from the survey was that residents wanted more than an isolated household number: they also sought health, causal, historical, neighborhood, and response context through which a result could become meaningful. Two survey measures support this reading. Asked how they wished to engage, residents chose several aims at once: understanding the problem ($64.4\%$), learning its cause ($40\%$), helping find solutions ($23.3\%$), and raising awareness ($23.3\%$). Asked to rate topics, roughly nine in ten rated each of four as important: contaminants, the safety of drinking and cooking water, long-term health, and the source of the problem. Residents thus showed broad interest, and no single topic stood in for the others. Health was the strongest single priority, with $88.9\%$ rating long-term health risks as critical, and focus-group participants stressed lead's invisibility, as $ES01$--$EP4$ put it: \emph{``you cannot see, taste or smell lead\ldots to me, that's very important.''}

Yet residents could not easily assemble this understanding on their own. Most did not know where to find information about their local water quality ($61\%$), had never had their water tested for lead ($70\%$, with a further $18\%$ unsure), and did not know whether their service line had been replaced ($72\%$). Familiarity fell sharply from the contaminant itself (lead, $42.3\%$) to the regulatory language that frames official reporting, such as the Safe Drinking Water Act ($7.8\%$) and Maximum Contaminant Level ($6.6\%$), so the very terms needed to interpret a city report were unfamiliar. About $28\%$ reported visible problems such as discoloration, and $47\%$ had noticed recent changes in their water, yet most had no reliable way to tell whether their water was affected. One focus-group participant described the starting point: she had \emph{``heard of lead, but had no real idea\ldots about it''} ($ES02$--$EP5$) before reading the study materials. Residents thus arrived with a broad demand for understanding they lacked the means to satisfy, and met it by turning to the community organization.

\begin{figure*}
\includegraphics[width=0.955\textwidth]{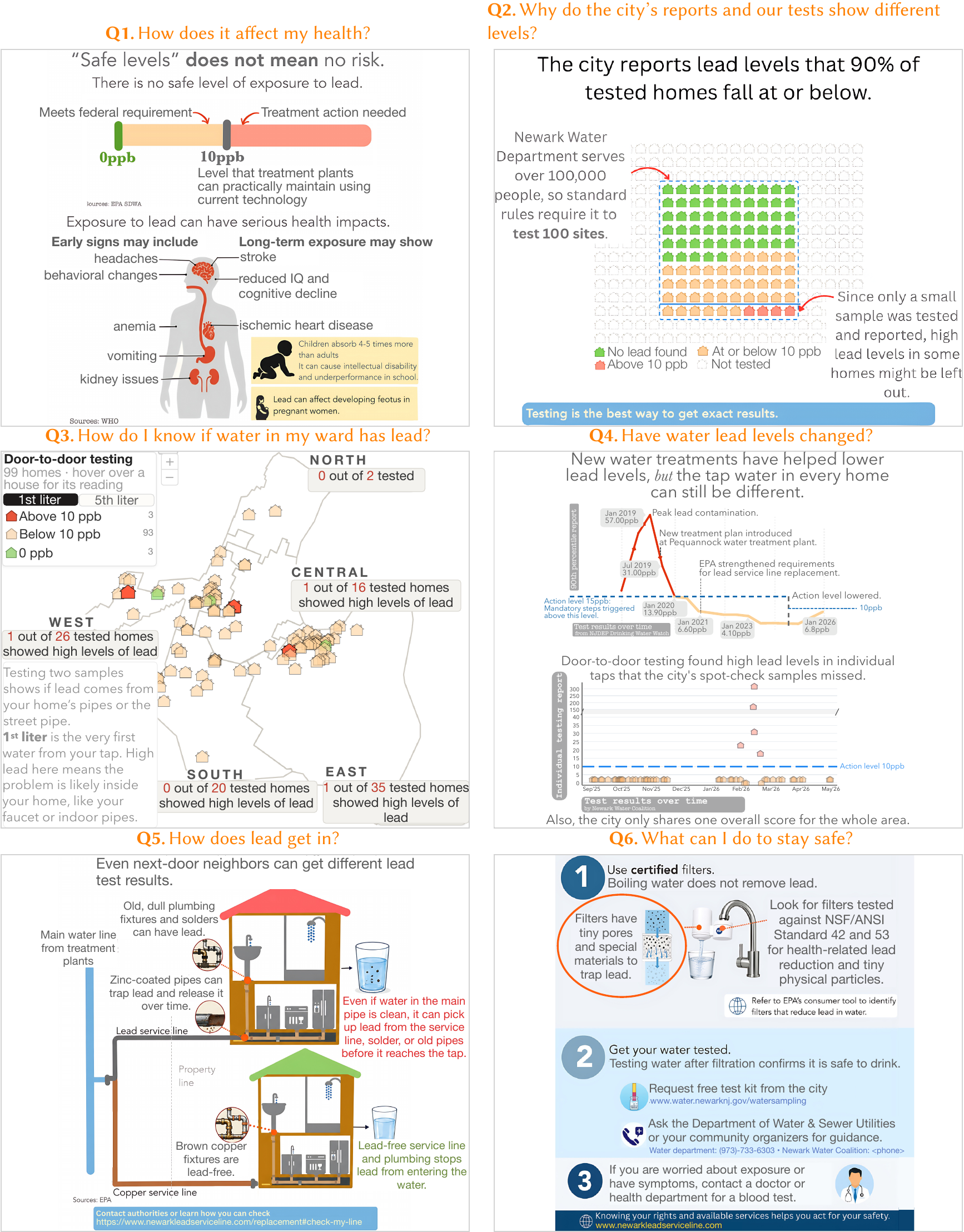}
\vspace{-0.1in}
  \caption{\textbf{The six message infographics.} Each infographic answers one recurring resident question (\textbf{Q1} to \textbf{Q6}) and pairs a plain-language claim with a graphic that makes its evidential basis legible. (Font sizes in the infographics have been altered for readability; original versions are available in the supplemental material.)}
  \Description{A three-by-two grid of six infographic panels, one per recurring resident question about lead in drinking water. Q1, ``How does it affect my health?'', shows that below the action level is not zero risk and lists possible short- and long-term health effects on a body diagram. Q2, ``Why do the city's reports and our tests show different levels?'', explains that the city reports the level ninety percent of a roughly one-hundred-site sample fall at or below, so high readings in some homes can be left out. Q3, ``How do I know if water in my ward has lead?'', is a ward-level map of de-identified door-to-door test results, colored by whether homes tested below or above the action level or were not tested, and notes that testing is the only way to know a specific home. Q4, ``Have water lead levels changed?'', plots the citywide ninetieth-percentile result over time against treatment and policy milestones while noting that individual homes can still differ. Q5, ``How does lead get in?'', is a cutaway of a home and service line showing where lead enters and why neighboring homes can differ. Q6, ``What can I do to stay safe?'', gives ordered steps: use a certified filter, get the water tested, and contact the utility, community organizers, or a doctor.}
  \label{fig:messages}
\end{figure*}

\subsection{Focus Groups: reasoning about the crisis}
We held the two focus groups in English and Spanish so that language was not a barrier to participation, seating each around a review of publicly available reporting and the survey findings. Moderators walked participants through the public reporting, including a recent citywide lead trend, and then asked open questions about what they found trustworthy, where they thought the information came from, and what would make it more credible, letting residents raise household concerns in their own terms. The focus groups let us observe how residents reasoned about the water quality crisis. The project's household test dataset was unavailable during the formative focus groups, so participants worked only from public reporting and their own experience. Rather than seeking generic information about lead, they worked through household-specific risk, institutional response, and actionable remedies.

Trust in official reporting hinged on whether residents could reconcile city-level data with their lived experience. Drawing on her own prior test result, one participant ($ES02$--$EP5$) asked: \emph{``Here it says that there's no lead in the 2024 to 2025 graph. Is that certain?\ldots How is there lead in my water, but within the graph they're saying there's no lead?''} Authoritative backing did not settle her concern; the difficulty was bridging aggregate reporting and a household reality, the cross-scale reconciliation the probe was later built to support.

Participants also demanded evidence of accountability. One ($ES01$--$EP3$) asked \emph{``how long it's been bad, what can you do to avoid it\ldots what are we doing about it?''} Visible efforts, such as pipe replacements, testing notices, and fountain closures, served as necessary proof of progress, and claims without observable action met deep skepticism.

Residents recognized that risk varied house to house with pipe age and condition. As one put it, \emph{``my house might have it, the next house might not have it''} ($ES01$--$EP4$). One whose home had previously been tested described how a personal result had reshaped her behavior: \emph{``before I received my test\ldots I used to cook with the water\ldots but after they did my testing, now I don't cook with the water in my home''} ($ES02$--$EP5$). These observations pointed to a design implication we later explored in the probe: co-presenting localized results with their practical implications, rather than in isolation, to connect evidence to action.

Finally, residents held consequential misconceptions about protection, such as assuming boiling removes lead: \emph{``I thought that boiling\ldots take out everything\ldots it'll be purified\ldots I didn't know that''} ($ES02$--$EP6$). This marked a gap between the information residents wanted (how to avoid exposure) and the guidance they needed (distinguishing effective from ineffective actions).

\subsection{Deriving Sensemaking Frames}

\begin{table*}[t]
  \centering
  \footnotesize
  \caption{\textbf{The six messages as design commitments.} For each resident question, shown as an infographic in Figure~\ref{fig:messages}, the table gives the evidence relation it makes inspectable, the interpretive support it was intended to give, and the scope safeguard it had to respect.}
  \label{tab:messages}
  \setlength{\tabcolsep}{5pt}
  \begin{tabular}{@{}p{1.7cm}p{2cm}p{3cm}p{3.2cm}p{3.5cm}@{}}
    \toprule
    \textbf{Questions} & \textbf{Resident question} & \textbf{Evidence relation} & \textbf{Intended design support} & \textbf{Scope safeguard} \\
    \midrule
    \textbf{Q1} Health & How does it affect my health? & scientific explanation and household concern & calibrated entry and risk framing & avoid a safety binary and symptom self-diagnosis \\
    \textbf{Q2} City vs.\ local & Why do the city's reports and our tests show different levels? & official explanation of reporting strategy & explain sampling, percentile, and scope & neither source is false; the screen does not diagnose a home \\
    \textbf{Q3} Local awareness & How do I know if water in my ward has lead? & de-identified local test observations and household question & make local coverage and variation inspectable & no street addresses or precise locations; an observed value does not establish conditions at another address \\
    \textbf{Q4} Change over time & Have water lead levels changed? & system trend and local context & contextualize trends and interventions & a trend does not certify a current household condition \\
    \textbf{Q5} Causality & How does lead get in? & infrastructure explanation and heterogeneity & explain plausible variation & variation is not attributed to a resident's own pipes \\
    \textbf{Q6} Effect and Action & What can I do to stay safe? & interpreted uncertainty and response pathway & identify responses, actors, and support & distinguish temporary mitigation from remediation, and individual from institutional responsibility \\
    \bottomrule
  \end{tabular}
  \Description{A six-row table, one row per resident question Q1 through Q6: health; city versus local reporting; local awareness; change over time; causality; and effect and action. For each question, four columns give the reader-facing wording, the evidence relation it makes inspectable, the interpretive support it was intended to provide, and the scope safeguard it had to respect, such as avoiding a safety binary or not treating an observed value as an address-level diagnosis.}
\end{table*}

{To turn these findings into design requirements, we derived five information frames through a hybrid, collaborative analysis: the research team read open-ended survey responses and focus-group transcripts inductively to surface recurring resident priorities, then mapped those priorities deductively onto Klein's data-frame theory of sensemaking~\cite{klein2007}, reconciling differences through research team discussion. We finalized the set at five frames once each priority mapped onto a distinct evidence relation and further review surfaced no uncovered concerns. 

Because one frame required two distinct prompts, we operationalized the five frames as six questions ($Q1$--$Q6$) for residents. Four frames corresponded one-to-one with a priority residents raised: health concerns (\textbf{Health Frame}, $Q1$), evidence of progress over time (\textbf{Historical Context Frame}, $Q4$), risk varying across homes (\textbf{Causality Frame}, $Q5$), and guidance correcting misconceptions (\textbf{Effect and Action Frame}, $Q6$).
The \textbf{Awareness Frame} was an exception, requiring two questions ($Q2$ and $Q3$) to unpack a tension in our formative data. For example, when one participant read a state-level trend graph showing almost no recent lead yet recalled her own home test detecting lead ($ES02$--$EP5$), her difficulty was not reading either number, but reconciling an aggregate source with a tap-level result. Addressing this gap required separating \textit{why} sources diverge from \textit{how far} local evidence generalizes. 

Consequently, we posed the Awareness Frame as two distinct questions: $Q2$ makes source discrepancies inspectable (why city sampled reports and local tests disagree), whereas $Q3$ defines scope (what de-identified results from nearby homes can and cannot establish about an individual household). Table~\ref{tab:messages} details each frame's evidence relation and scope safeguard. Together, these frames related aggregate reports, scientific context, and local observations rather than presenting them in isolation, helping residents link systemic reporting to household concerns and identify condition-dependent response pathways. In the sessions that followed, residents interrogated and re-related these questions through a process we characterize as \textit{situated reconciliation}.}

\section{Designing the Probe}

The probe was designed to make the relationships and limits among official reporting, scientific explanation, and local test observations available for discussion, not to determine whether any participant's home had lead. Its form followed from the sensemaking frames derived from the formative study, shaped by volunteer feedback before we fixed the evaluated artifact. We use \emph{probe} for an interactive arrangement of six question-led infographics, each pairing plain-language text with a visualization; our claims concern which representational and encoding choices entered residents' judgments during facilitated discussion, not a general-purpose visualization system. 

The infographics were realized in a web-based interface with two layouts, a guided view and a co-present ``newspaper'' view (supplemental video). We used an on-screen arrangement rather than fixed handouts for two reasons: residents could move between the six questions and set one source against another whenever a concern arose, and because that movement happened on a shared screen, a moderator could follow it and we could later identify when residents raised concerns about their own households.

\subsection{Evidence configuration}

The formative study yielded recurring resident questions rather than a fixed set of requirements. We organized the probe around them, so that residents could navigate by their own concerns rather than by data-source categories or the structure of a water-quality report, starting with their questions and then revealing the relevant data sources, explanations, and response pathways.

The probe placed several materials in relation to one another, and Figure~\ref{fig:evconfig} lays out that configuration. The configuration is a design device, not a model of how participants reasoned. It names the materials and the resident-facing questions the probe made available, not the order in which anyone used them. The probe displayed de-identified local test observations as enlarged house glyphs at coarse spatial resolution, so residents could inspect local variation. 

Three choices kept the map from working as an address lookup. It omitted street addresses, placed each glyph on a ward-boundary base map with a small positional jitter, and limited zoom to the range between all wards and a single ward. Hovering over a glyph showed the test value for that observation and no address. These choices make casual address inference harder, though they do not amount to a formal anonymity guarantee. Scientific explanation of sampling, lead pathways, and health effects connected the official and community sources while preserving their differences in scale, method, and evidentiary status. A resulting view offered local context for a household question, but a value observed at one location could not establish conditions at another home. 

The official figure was the ninetieth-percentile lead result \cite{epalcri} from the state drinking-water monitoring database, filtered to the city for 2025. The local observations came from the organization's home testing. Between September 2025 and May 2026, the organization collected 100 household screens, drawn from first- and fifth-liter samples. One screen lacked the address the map required, so the probe uses the remaining 99. Laboratory analysis backed the official record, and field measurements backed the door-to-door tests, part of the difference in method and evidentiary status that the display preserved.

\subsection{Literature-informed, vernacular design}
We treated prior visualization and health-communication research as a source of candidate strategies and anticipated failure modes, not a recipe for a locally appropriate artifact \cite{segel2010,hullman2011,harrison2015,reinecke2014}: familiar icon arrays and color cues can support comparison but may also invite literal or binary readings, making local critique necessary.

Two visualization researchers on the team developed candidate graphics, discarding many before review. Community volunteers then read the candidates in collaborative think-aloud conversations, not usability tests, and made specific changes: for each candidate we asked what drew attention, what the volunteer understood, whether it addressed the question, and what they wanted to know next \cite{communitycrit,communityclick,aitamurto2015}. The interface went through two versions before evaluation, a first used in the volunteer sessions and a second, incorporating their feedback, used with residents; a later version added a Spanish translation, and a final confirmation pass froze the evaluated version.

Two organization volunteers brought contrasting expertise: one coordinates door-to-door lead testing and regularly explains results to residents, the other approached the materials without comparable technical experience. We involved volunteers rather than residents at the iterative design stage because repeated review would have demanded sustained time from residents already managing household and water-quality concerns; this was a partnership decision, not a claim that volunteers represent all residents. Through their ongoing work connecting households to testing and resources, the volunteers acted as community-facing liaisons for design iteration, while residents' formative and evaluative participation remained the basis for understanding their concerns \cite{dickinson2019,daepp2023}. Volunteer critique influenced specific encodings, outlined below.

For \textbf{Q1} (\emph{How does it affect my health?}), an initial two-color threshold invited a safe-or-unsafe reading; after a volunteer noted that falling below the action level is not zero exposure, we moved to a three-band treatment that keeps the action level from reading as a zero-risk line \cite{maceachren2012,padilla2021}. This reduced but did not remove the panel's harm-avoidance responsibility: green can still read as safe, and a body diagram with an effects list can invite symptom matching, a risk the study later made visible.

For \textbf{Q2} (\emph{Why do the city's reports and our tests show different levels?}), the design went through three candidates: a treemap of the sampled percentile, set aside as too complex; a text-only explanation of the ninetieth-percentile measure, which did not prompt further questions; and the annotated icon array we kept, which depicts the sampled percentile schematically, without the specific homes in the regulatory sample, to make the scope and method of the city's report visible without suggesting it is deceptive. One volunteer's question, ``if you want to be certain, where would I get testing?'', led us to link the sampling limits in \textbf{Q2} to the response pathways in \textbf{Q6} \cite{padilla2021,ziemkiewicz2008,fischhoff2014}.

For \textbf{Q3} (\emph{How do I know if water in my ward has lead?}), an early array of individually tested homes became a coarse local map after volunteers asked to see their own ward; the revision raised local relevance while withholding street addresses and precise locations, so the map made local variation inspectable without serving as an address-level report \cite{ziemkiewicz2008}.

For \textbf{Q4} (\emph{Have water lead levels changed?}), we reduced simultaneous annotations and separated the system-level trend from the explanation of household variation, which volunteers had found hard to parse. For \textbf{Q5} (\emph{How does lead get in?}), volunteers preferred matched house silhouettes so that comparable structure made infrastructure differences salient; the panel presents plausible pathways of variation rather than diagnosing any home's source of lead.

For \textbf{Q6} (\emph{What can I do to stay safe?}), neutral language became ordered, concrete recommendations after volunteers reported that residents need low-friction pathways and named contacts; we did not include product-specific links because filter suitability, certification, cost, and eligibility vary and require locally accountable guidance, so the probe named general pathways while participants reached the organization's testing, filter, and referral support. The action level in these panels is the federal lead figure, lowered from 15 to 10 parts per billion in 2024, marking the threshold that triggers mandatory action rather than a safe exposure level.

\subsection{The evaluated design probe: messages and layouts}

\begin{figure*}
\vspace{-0.15in}
 \includegraphics[width=0.87\textwidth]{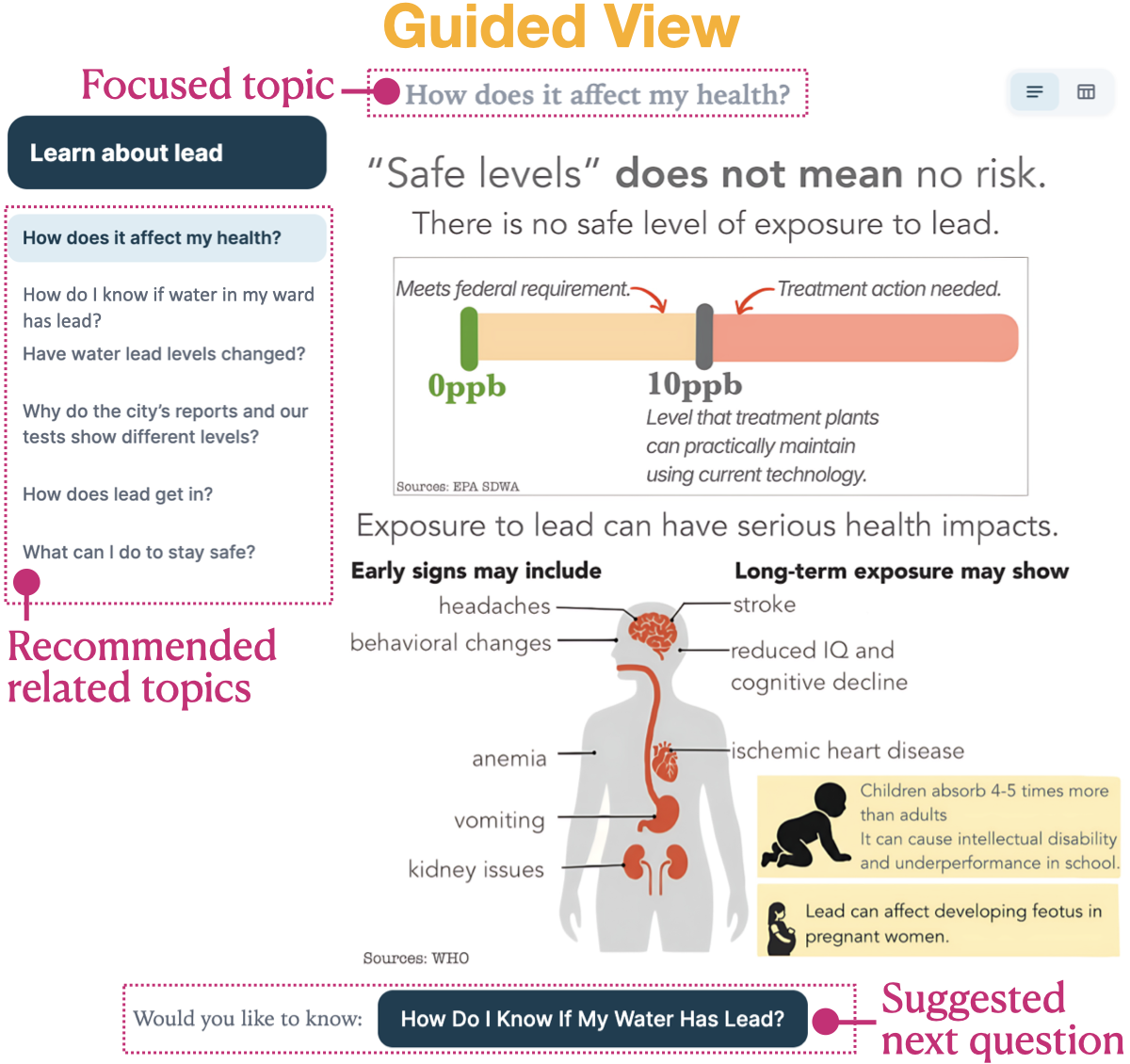}
  \caption{\textbf{The Guided View.} It presents topics sequentially, offering follow-up prompts to scaffold continuous information seeking. Unlike the co-present newspaper layout shown in Figure~\ref{fig:newspaper-layout}, it presents one question at a time, pacing attention.} 
\Description{The guided search view shows a recommended list of topics to explore, with a suggestion for a follow-up topic after reading the information on the focused topic. To be read in contrast with the co-present newspaper layout.}
\label{fig:guided-view}
\end{figure*}

The probe presents six question-led messages, one per recurring concern (Figure~\ref{fig:messages}; Table~\ref{tab:messages}). The messages organize relations among evidence sources rather than directly comparing participant-specific results. Table~\ref{tab:messages} summarizes the six as design commitments: each pairs a resident question with an evidence relation, an intended form of interpretive support, and a safeguard against overclaiming.

\begin{figure*}
 \includegraphics[width=0.89\textwidth]{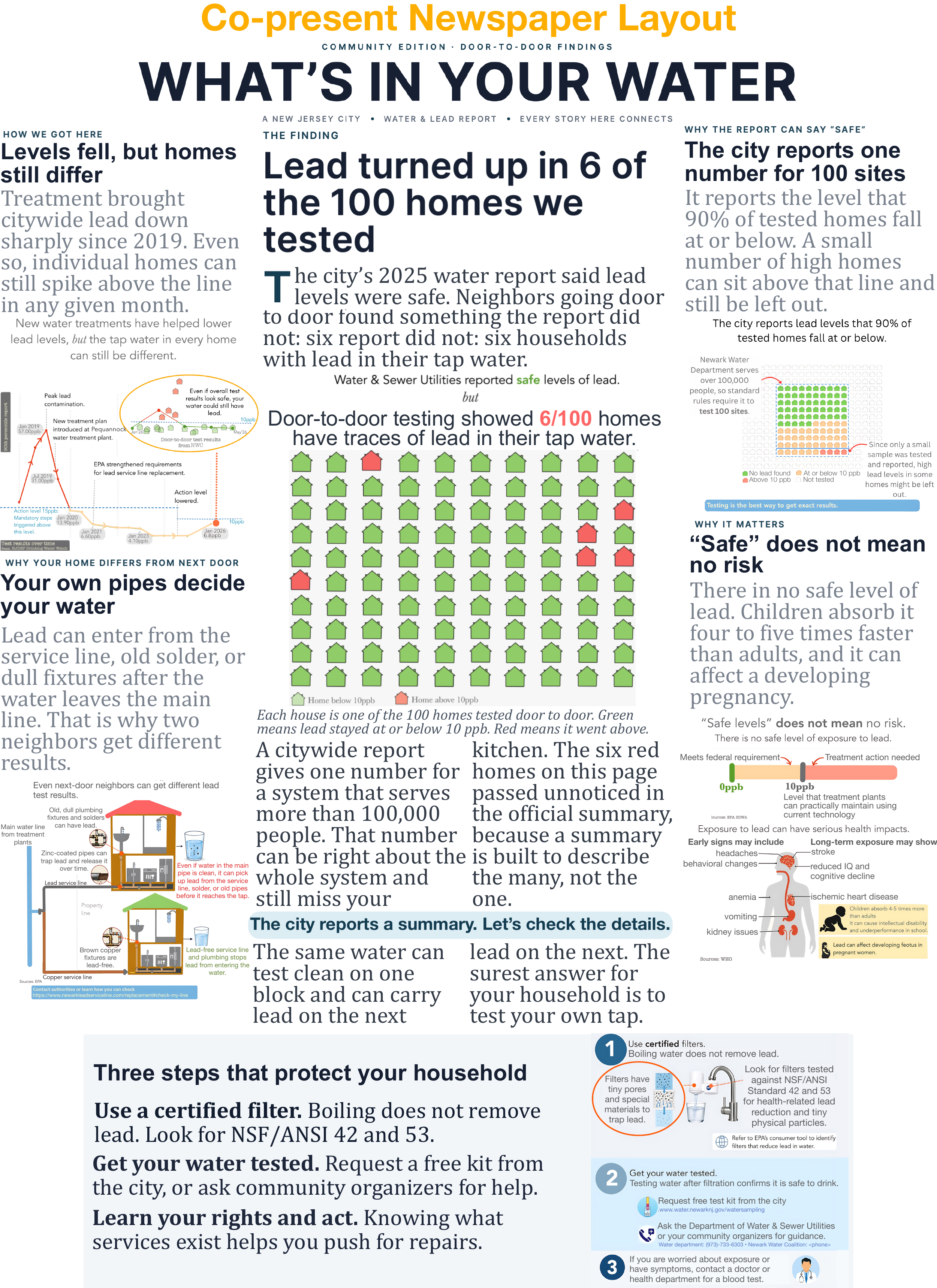}
  \vspace{-0.1in}
  \caption{\textbf{The co-present Newspaper Layout.} It provides a single-view overview of all the questions listed in Figure~\ref{fig:messages}, offering readers an immediate overview. Unlike the Guided View in Figure~\ref{fig:guided-view}, it presents a central lead story surrounded by shorter related items. Fonts in this image have been altered for readability; the original version is available in the supplemental material.} 
\label{fig:newspaper-layout}
\Description{A co-present newspaper layout carries all six messages at once, with a central lead story surrounded by shorter related items. To be read in contrast with the guided view.}
\end{figure*}

We showed this web-based realization on a shared screen; participants selected questions and directed navigation, with moderator assistance where needed. Its two layouts (Figures~\ref{fig:guided-view} and~\ref{fig:newspaper-layout}) carried identical content and differed only in organization and pacing. We alternated the first layout across sessions, and the records confirm the order for all but one of the eight sessions. 

The two layouts foregrounded a familiar tension in narrative visualization between author-driven sequencing and reader-driven exploration \cite{segel2010}. We used them as design provocations rather than conditions in an effectiveness comparison, so participants' responses indicate situated preferences and tensions, not a universally superior layout.

The final artifact was a research probe used within facilitated group discussions, not a diagnostic or service-delivery system: it made general response pathways and local support visible but did not identify an address, certify household conditions, replace individualized testing or professional guidance, or deliver resources; participants retained access to the organization's testing, filter, and referral services. This scope let the evaluation examine how participants connected the available evidence to household questions and described the conditions needed to follow through.

\begin{table*}
  \centering
  \small
  \setlength{\tabcolsep}{6pt}
  \renewcommand{\arraystretch}{1.18}
  \caption{\textbf{Component-level analytic trace of interpretive work in the facilitated group discussions.}
  For each probe component, the trace records the interpretive work or tension observed in the discussions and whether it was addressed in the display, through facilitation, or left unresolved. It synthesizes illustrative interactional episodes; it is not a frequency count or a controlled comparison of component effects.}
  \Description{A table with one row per probe component, showing the interpretive work or tension observed and whether it was addressed in the display, through facilitation, or remained unresolved.}
  \begin{tabularx}{\linewidth}{
    @{}
    >{\raggedright\arraybackslash}p{0.18\linewidth}
    Y
    >{\raggedright\arraybackslash}p{0.25\linewidth}
    @{}
  }
    \toprule
    \textbf{Component} &
    \textbf{Observed interpretive work or tension} &
    \textbf{Where or how addressed} \\
    \midrule

    \textbf{Q1} health and risk framing &
    Salient visuals drew attention; threshold colors and an effects list could invite over-inference &
    Partly unresolved \\

    \textbf{Q2} city report vs.\ local &
    Participants questioned coverage and what the official figure could establish &
    Partly addressed by annotation and discussion \\

    \textbf{Q3} local observation map &
    Local observations enabled geographic comparison but did not establish a household's condition &
    Household testing stayed outside the probe \\

    \textbf{Q4},\,\textbf{Q5} trend and variation &
    Aggregate improvement and matched-home comparison did not settle household questions or fix responsibility &
    Contextual, not diagnostic \\

    \textbf{Q6} response pathways &
    Participants formed conditional plans whose feasibility depended on cost, authority, and infrastructure &
    Required support beyond the display \\

    Guided and co-present layouts &
    Participants voiced divergent preferences for stepwise reading and for overview &
    Context-specific tension \\

    PPB unit &
    In one episode the display left a unit unexplained &
    Resolved by a moderator \\
    \bottomrule
  \end{tabularx}
  \label{fig:components}
\end{table*}
\section{Empirical Study}

\begin{figure*}[t]
  \centering
  \includegraphics[width=0.91\textwidth]{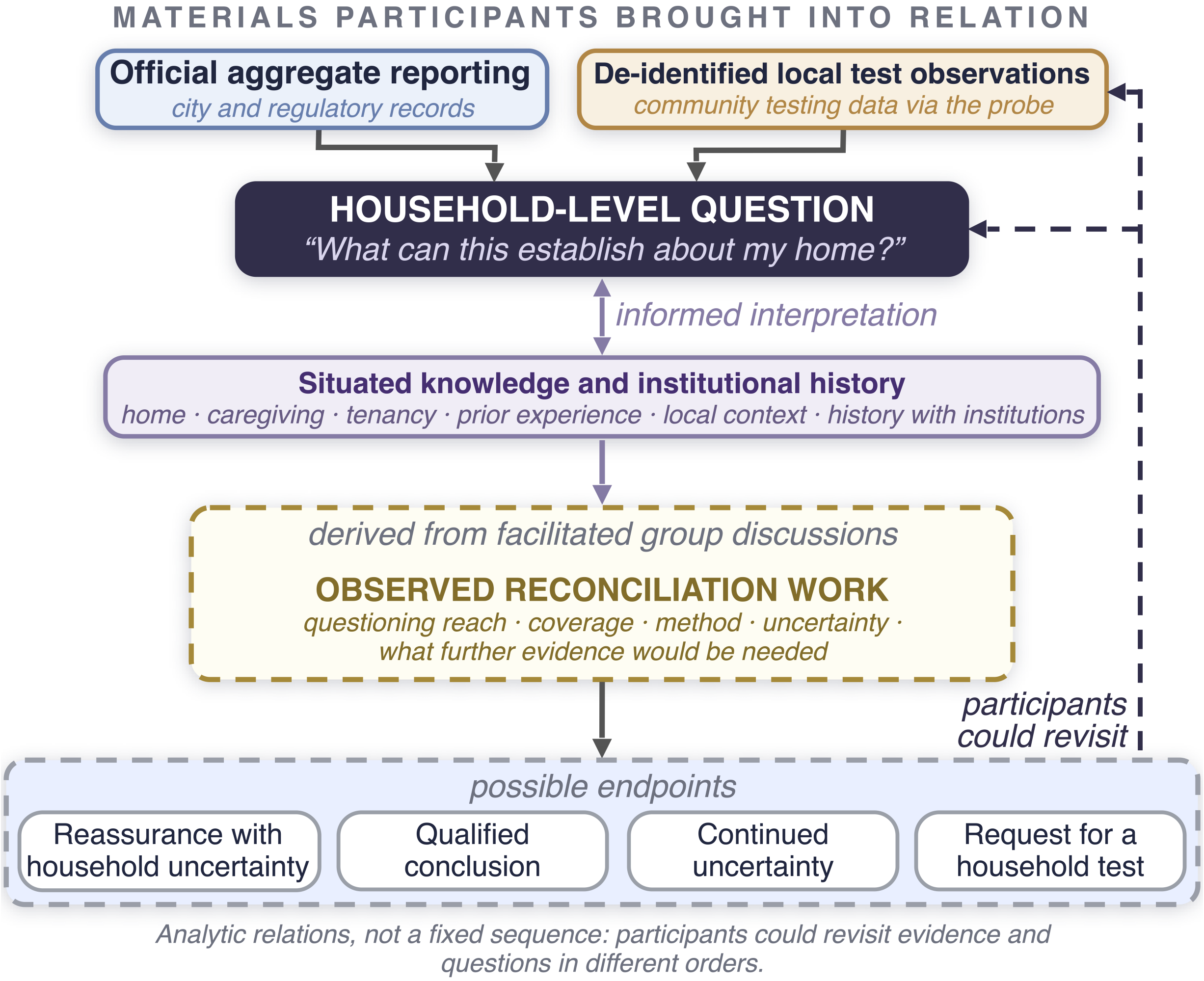}
  \caption{\textbf{Situated reconciliation as an analytic synthesis of facilitated group discussions.} Derived from discussion episodes, it summarizes how participants brought official aggregate reporting, de-identified local test observations, and situated knowledge to a household-level question. The figure is not a prescribed workflow or a fixed sequence: participants moved among sources and questions in different orders. Reconciliation could yield reassurance alongside household uncertainty, a qualified conclusion, continued uncertainty, or a request for household-specific testing.}
  \Description{A vertical flow diagram titled "materials participants brought into relation." At the top, two boxes, official aggregate reporting (city and regulatory records) and de-identified local test observations (community testing data via the probe), feed downward into a dark central box, the household-level question "what can this establish about my home?". A double-headed arrow labeled "informed interpretation" links it to a box of situated knowledge and institutional history (home, caregiving, tenancy, prior experience, local context, history with institutions). Below, a dashed box of observed reconciliation work (questioning reach, coverage, method, uncertainty, and what further evidence would be needed) leads to four endpoint boxes: reassurance with household uncertainty, qualified conclusion, continued uncertainty, and request for a household test. A dashed return arrow labeled "participants could revisit" loops back to the top, and a note states the relations are not a fixed sequence.}
  \label{fig:model}
\end{figure*}

We used the probe in eight facilitated group discussions with seventeen residents, analyzing how participants assessed the household reach of official and local evidence, how the display and facilitated arrangement supported or left that work unresolved, and how affordability, housing tenure, authority, and infrastructure bounded proposed responses. Our claims concern in-session reasoning, stated intentions, and perceived feasibility, not subsequent behavior or capability. Each finding below links a documented episode to the piece of situated reconciliation it instantiates and to a design requirement it surfaces for communicating evidence at mismatched scales, as Table~\ref{tab:spine} collects.

\subsection{Analysis}

No participant had a household-specific result to reason from within the probe, which showed de-identified local observations rather than household-level data (Section~\ref{sec:method}); all seventeen reasoned without a personal number, whatever their own testing status. Two earlier focus groups, held before the probe existed, inform the analysis as formative context only, not as a before-and-after comparison. Quotes are lightly cleaned, with meaning preserved; identifiers pair a session and a participant, as in \spair{S05}{P10}. For each excerpt we recorded whether a moderator turn preceded it and whether it stated a response.

We analyzed the discussions with reflexive thematic analysis \cite{braun2006}. After transcribing and verifying about eight hours of audio, three team members coded the transcripts and wrote analytic memos \cite{birks2008,mohajan2022}, and we developed the higher-level themes below by comparing codes and memos across transcripts. For the component-level trace (Table~\ref{fig:components}), we mapped interface-anchored segments to a pre-decision access-cost taxonomy \cite{schulze2025}, keeping a segment only where talk was tied to a specific screen. Each transcript had one primary coder, and we relied on descriptive memos rather than intercoder-agreement metrics.

\subsection{Cross-session profiles}
Table~\ref{tab:profiles} presents analytic profiles across the eight discussions, from transcript excerpts, screen-linked coding, and post-session memos. The profiles are an analytic overview, not independently coded outcomes or a frequency count, showing this judgment in full, partial, divergent, and absent forms across the eight sessions. \sid{S01} provides the most fully documented trajectory and is examined next.

\begin{table*}[t]
  \centering\small
  \setlength{\tabcolsep}{5pt}
  \renewcommand{\arraystretch}{1.15}
  \caption{\textbf{Cross-session profiles of situated reconciliation.} The table summarizes the forms of cross-scale evidential judgment documented in each facilitated discussion, their interpretive endpoints, and related action or capability implications. It is an analytic overview rather than a frequency count or a claim that every session followed a fixed sequence.}
  \label{tab:profiles}
  \begin{tabular}{@{}p{0.09\textwidth}p{0.29\textwidth}p{0.27\textwidth}p{0.27\textwidth}@{}}
    \toprule
    \textbf{Session} & \textbf{Reconciliation work} & \textbf{Evidential endpoint} & \textbf{Action or capability implication} \\
    \midrule
    \sid{S01} & Household frame, local map, coverage challenge, and collaborative reframe & Qualified reading; household evidence requested & Requested repeat household testing \\
    \sid{S02} & Official reporting tested against prior knowledge and concern & Official evidence questioned as insufficient for a household conclusion & Planned independent verification \\
    \sid{S03} & One city-level figure reconciled against different situated references & Reassurance for one participant; insufficiently representative for another & Filter and testing options bounded by cost \\
    \sid{S04} & Household heterogeneity discussed; one participant deferred to organizational guidance & Partial reconciliation; no independent household-level conclusion & Possible action depended on landlord or organizational guidance \\
    \sid{S05} & Sampling coverage challenged using remembered household and neighborhood evidence & Concern about the official result's representativeness remained & Wider testing requested; responsibility located beyond the household \\
    \sid{S06} & Technical comprehension and misconception correction; limited assessment of evidential reach & No clear reconciliation endpoint documented & Protective intent articulated \\
    \sid{S07} & Sampling coverage and inference about an untested home examined & Household conclusion withheld pending testing & Testing requested; response bounded by tenure \\
    \sid{S08} & Aggregate reassurance held alongside household uncertainty & Reassurance and unresolved household uncertainty coexisted & Household testing identified as the appropriate next step \\
    \bottomrule
  \end{tabular}
  \Description{An eight-row table, one row per facilitated discussion S01 through S08. For each session, three columns summarize the cross-scale evidential work observed, the interpretive endpoint reached (for example, a qualified reading, a request for household testing, a partial reconciliation, or no clear endpoint), and the related action or capability implication, such as a plan bounded by cost or tenure. It is an analytic overview rather than a frequency count.}
\end{table*}

\subsection{Assessing evidential reach: Detailed account of a session}
In one session (\sid{S01}), the moves that Figure~\ref{fig:model} abstracts appear together. \pid{P01} opened from an \emph{initial household frame}, setting the neighborhood map (\textbf{Q3}) against a question about her own tap, \emph{``this map doesn't tell you whether your house has lead.''} \emph{Discrepant evidence} followed: after the moderator noted that, of about twenty homes tested in the area, none had shown elevated lead, the pair read the aggregate as not yet answering that question. The household question was \pid{P01}'s own, raised before the moderator read out the per-area counts; facilitation supplied the sampling numbers, not the question. A \emph{challenge to coverage} came next, as \pid{P02} assessed warrant rather than accuracy, \emph{``they probably took different spots,''} and separated rejecting a result from questioning its reach, \emph{``it's not that the information is wrong, it's that you need to go deeper and keep doing analyses across more places.''} 

A \emph{collaborative reframing} then revised the reading: \pid{P02} re-related the map to the health panel, \emph{``that ninety-three percent needs treatment too,''} and after the moderator recalled that the lighter houses had first read as safe, the pair reached a \emph{qualified interpretation}, \emph{``not fine, but less lead.''} The endpoint was neither consensus nor certainty but a \emph{request for household testing}: \pid{P02} asked the team to \emph{``come do the lead test again,''} and \pid{P01} said she wanted her own home tested. This episode grounds Figure~\ref{fig:model}: collaboration produced the interpretation, while situated reconciliation names its object, the warrant connecting a neighborhood-scale map to a household conclusion. The requirement this surfaces is concrete: a display should make the coverage and geographic reach of its evidence inspectable, so that a reader can see what a neighborhood-scale result does and does not establish about a particular home.

\subsection{Boundary cases}
Reading \sid{S01} alongside the other sessions clarifies the construct's boundaries and guards against fitting every discussion into one trajectory. \sid{S01} is a full instance: the pair judged the map's scope against a household question and concluded that further household evidence was needed. \sid{S06} shows a partial case, in which participants understood the material but did not go on to judge what it meant for their own homes. They corrected the misconception that boiling removes lead and followed the explanation of how contamination enters a home, but the discussion did not turn to whether the evidence warranted a conclusion about their own household. The session therefore shows comprehension and concern without the judgment of warrant that completes the construct. 

A third pattern is non-reconciliation by deference: in \sid{S04}, one participant, already told by the organization that her water contained some lead, relied on that guidance and an existing routine, planning a laboratory test for her child only \emph{``if symptoms appear''} (\spair{S04}{P08}) rather than assessing what the de-identified evidence could establish across scales. These contrasts place situated reconciliation between comprehension and deference: it requires bringing a scale or scope mismatch to bear on a consequential situated question, which not every informed or trusting discussion did.

\begin{table*}[t]
  \centering\small
  \setlength{\tabcolsep}{5pt}
  \renewcommand{\arraystretch}{1.2}
  \caption{\textbf{Three episodes show parts of situated reconciliation and the design requirement each implies, and two boundary episodes mark where the construct stops.} For \sid{S01}, \sid{S05}, and \sid{S08}, the table gives what residents did, the part of situated reconciliation the episode shows, and the requirement it implies for communicating evidence at mismatched scales. For the boundary cases \sid{S06} and \sid{S04}, the last column gives a scope limit in place of a requirement. The evaluated probe surfaced these requirements rather than fully encoding them.}
  \label{tab:spine}
  \begin{tabular}{@{}p{0.085\textwidth}p{0.30\textwidth}p{0.285\textwidth}p{0.245\textwidth}@{}}
    \toprule
    \textbf{Episode} & \textbf{What residents did} & \textbf{Piece of situated reconciliation} & \textbf{Design requirement surfaced} \\
    \midrule
    \sid{S01} & Judged a ward-level map against a question about their own tap and asked to have the home retested & Challenging the coverage and reach of local evidence & Make the coverage and geographic reach of evidence inspectable, and mark what it cannot establish about a home \\
    \sid{S05} & Separated a regulatory minimum from representativeness, \emph{``only required for a hundred sites''} & Assessing the sufficiency of a sampled official figure & Expose the sampling scope and method behind an aggregate value, not only the value itself\\
    \sid{S08} & Held reassurance and doubt together, \emph{``a little peace, but one of those could be my house''} & Reconciling an aggregate reading with unresolved household uncertainty & Represent what the evidence does and does not establish, rather than implying a settled household conclusion \\
    \midrule
    \sid{S06} & Corrected misconceptions and understood the material, but no explicit judgment about what the evidence established for their home was documented & Comprehension without a warrant judgment (boundary) & Scope limit: legibility support is necessary but does not by itself surface reach \\
    \sid{S04} & Deferred to organizational guidance and an existing routine instead of assessing the evidence across scales & Non-reconciliation by deference (boundary) & Scope limit: a requirement cannot assume residents will assess warrant unaided \\
    \bottomrule
  \end{tabular}
  \Description{A five-row table linking episodes to situated reconciliation and design requirements. The first three rows, S01, S05, and S08, each show what residents did, the situated reconciliation it instantiates, and the design requirement it surfaces: making coverage and reach inspectable, exposing sampling scope and method, and representing what evidence does and does not establish. The last two rows, S06 and S04, are boundary cases, comprehension without a warrant judgment and non-reconciliation by deference, each stating a scope limit rather than a requirement.}
\end{table*}%

\subsection{Situated reconciliation: reach across the frames}

During the discussions, residents moved among household concerns, local and city evidence, questions of coverage and sampling, and possible responses. A resident might read a citywide figure (\textbf{Q2}) as partly reassuring yet question its household reach, turn to whether individual homes could be seen (\textbf{Q3}), resolve an unfamiliar term with a moderator, and reach a conditional next step (\textbf{Q6}) bounded by cost or authority. These moves did not follow a fixed order, and no session contained all of them.

\textbf{Cost of entry vs.\ existing concerns:} The probe was designed to lower the cost of entry, but entry often did not begin with the interface: care for children and household responsibility had already made the topic consequential, and the material met that concern rather than creating it, \emph{``now that I'm an adult with my own kids, I have to care ... you have to pay attention to everything''} (\spair{S07}{P13}).

Entry cost was therefore not the same as insufficient attention: a resident could arrive with intense concern yet without a well-calibrated sense of risk, and further personalization could intensify alarm, as when the health panel (\textbf{Q1}) invited a participant to match a persistent headache to a list of effects the data do not support (\spair{S01}{P01}). The task is not to make a risk feel personal but to meet an already personal concern without amplifying it, particularly where symptom lists or threshold colorings invite over-inference.

\textbf{Evidence reach:} These episodes pinpoint where readable information became a sensemaking problem: participants could extract the values yet still had to decide whether the evidence behind them supported a conclusion about their homes. Viewing the local door-to-door results (\textbf{Q3}), which showed only a handful of tested houses in her area, one participant raised the household question herself, unprompted, holding reassurance and household uncertainty together in a single sentence, \emph{``you don't see many houses in the city, so it gives me a little bit of peace, but one of those could be my house''} (\spair{S08}{P16}). \pid{P17} then requested testing for her own household. In \sid{S01}, participants explicitly questioned where the samples had been taken before requesting household testing. Both discussions surfaced a need for household-specific evidence, showing why a display should make clear what its evidence covers and what further evidence could answer a question about a particular home. \sid{S01} and \sid{S08} contrast two sessions; \sid{S03} adds a contrast within one session, as two participants read the same citywide figure and reached different endpoints: one found \emph{``six out of a hundred''} (\spair{S03}{P06}) reassuring by comparison, while the other judged the figure unrepresentative of a place she knew.

Judging reach also meant judging whether the evidence covered enough to answer the household question. They examined coverage directly, separating a regulatory minimum from representativeness, \emph{``that's disturbing, because it's only required for a hundred sites''} (\spair{S05}{P10}). We treat this as substantive inferential work within situated reconciliation, not a fourth pre-decision cost, and distinct from the taxonomy's metacognitive cost of selecting and evaluating a response strategy. This representational-scale difficulty sat alongside the vocabulary and unit costs other episodes revealed.

{What counted as enough differed by frame, because each frame asked the evidence a different household question. In the Awareness Frame (\textbf{Q2}, \textbf{Q3}), residents contested evidential reach directly, asking whether a sampled or ward-level result reached their tap (\sid{S01}, \sid{S05}, \sid{S08}). In the Health Frame (\textbf{Q1}), the difficulty ran the other way: a symptom list invited a participant to infer exposure from a non-specific headache (\spair{S01}{P01}). The Causality Frame (\textbf{Q5}) explained why homes differ, which made a neighbor's result a weak guide to one's own. In the Effect and Action Frame (\textbf{Q6}), the question was no longer what the evidence established but whether a response was feasible (\spair{S07}{P13}, \spair{S02}{P03}). In these episodes, then, what counted as enough depended less on how much evidence was shown than on the question it was asked to answer. This implies a display cannot settle reach on its own: each frame fixes what its evidence must reach, so a design has to make that reach visible question by question rather than treat the household question as one generic ask.}

\begin{table*}[t]
  \centering\small
  \caption{\textbf{The responses residents identified were constrained by money, housing tenure, and control over infrastructure, even when participants understood the evidence being discussed.} The table is an analytic summary: for each response pathway participants discussed, it gives the basis in the study, the conditions required, the actor with authority, and the feasibility constraint that bounded it. Rows differ in evidentiary basis, as the second column notes.}
  \label{tab:capability}
  \begin{tabular}{@{}p{0.15\textwidth}p{0.22\textwidth}p{0.19\textwidth}p{0.16\textwidth}p{0.16\textwidth}@{}}
    \toprule
    \textbf{Response pathway} & \textbf{Basis in study} & \textbf{Conditions stated} & \textbf{Actor with authority} & \textbf{Feasibility barrier} \\
    \midrule
    Obtain or use a filter & Participant plan and affordability concern & Cost; compatibility; cartridge replacement & Household; organization & Affordability \\
    Test household water & Participant request or plan & Availability; access; awareness & Household; organization; utility & Access to testing or information \\
    Repair or replace pipes & Participant discussion of renting and pipe control & Ownership; landlord or utility cooperation & Landlord; utility; city & Housing arrangements and infrastructure control \\
    Collective route & Participant proposal after a closing prompt & Coordination; institutional responsiveness & Residents; organization; institutions & Political and organizational capacity \\
    \bottomrule
  \end{tabular}
  \Description{A four-row table, one row per response pathway participants discussed: obtaining or using a filter, testing household water, repairing or replacing pipes, and a collective route. For each pathway, five columns give its basis in the study, the conditions it requires, the actor with authority over it, and the feasibility barrier that bounded it, such as affordability, access to testing, housing arrangements, or organizational capacity.}
\end{table*}

\subsection{Interpretive work in the facilitated arrangement}

Table~\ref{fig:components} shows how interpretive work was distributed across the display and facilitation. The clearest transfer occurred in the PPB episode: the display left the unit unexplained, and a moderator supplied the explanation (\sid{S03}); we treat this as one documented case, not evidence that moderators routinely absorbed comparable work. In another, a moderator redirected symptom attribution toward medical consultation rather than confirming a causal link (\spair{S01}{P01}).

\textbf{Use of the components:} Images and color, designed to lower entry cost, drew attention, \emph{``if I was on Instagram and I saw just the words, I would scroll right past it, but the colors, the pictures, that helps''} (\spair{S07}{P13}), while a color chosen for neutrality could carry an unintended meaning. The local map (\textbf{Q3}) made observations available for geographic comparison while leaving address-level questions unresolved; its ward-level coarseness, a conservative privacy baseline, ran counter to several residents' curiosity about street- or block-level results.

\textbf{View navigation:} Participants did not navigate the probe unaided. We alternated the starting layout across sessions: four opened in the guided view (\sid{S01}, \sid{S03}, \sid{S05}, \sid{S08}) and three in the newspaper view (\sid{S02}, \sid{S04}, \sid{S06}), with \sid{S07}'s log unsettled. Within sessions, moderators redirected participants toward the on-screen questions and pointed them to community partners when a concern went beyond the probe. They also clarified content: the belief that boiling removes lead surfaced in five sessions, and moderators acknowledged it instead of deflecting, after which participants resumed exploring, as when one recognized \emph{``boiling water is basically just making the water hotter; it is not going to remove the lead''} (\spair{S06}{P11}).

\textbf{Layout preference:} Participants expressed divergent layout preferences: some valued the guided view's focus (\spair{S06}{P11}), others the newspaper overview (\spair{S04}{P07}; \spair{S01}{P02}), and one proposed the guided view first with the overview as a concluding synthesis (\spair{S05}{P10}). Because we did not capture interaction traces distinguishing pacing from cross-checking, we treat these as design tensions, not comparative effects.

The support that made the material usable fell into four kinds, distributed differently between the artifact and the people around it. \textbf{Navigation} (moving through questions and layouts) was partly embedded in the question-led entry and sidebar, yet moderators still supplied recurring redirections. \textbf{Terminology} (units, sampling, regulation) was largely not embedded, as the unexplained \emph{``PPB''} showed (\sid{S03}). \textbf{Risk calibration} (interrupting symptom matching or a binary safe-or-unsafe reading) required a person (\spair{S01}{P01}). \textbf{Action-pathway} support (connecting a concern to testing, filters, a landlord, or health resources) could be named on the display but not delivered by it, and moderators routed concerns beyond the content to the organization's services. These episodes suggest a division between the support an artifact can carry and the support it cannot: navigation and some terminology can be designed in, as the question-led entry and sidebar partly did, but risk calibration and action pathways were supplied by a person or institution in every episode we documented. A design that assigned those to a visualization would either overload the display or shift interpretive and care work onto moderators and community organizations without acknowledging it.

\subsection{Conditional plans and unequal capacity to act}

The unit of evidence here is expressed feasibility and conditional planning during the encounter, not subsequent behavior. As participants articulated what the evidence might mean, they formulated branching plans that exposed conditions the representation could not supply. The clearest laid out a pathway, \emph{``we could get our water checked for the lead ... if we don't have any lead we can just get a filter ..., but if we do have lead, then we need to fix it''} (\spair{S07}{P13}). Each branch depended on a condition the display could not supply, and participants named three: affordability, as a filter out of reach, \emph{``we can't afford the ShopRite, they sell thirty, forty dollars''} (\spair{S02}{P03}); tenure, which decides who may act, \emph{``we renters, so we really don't deal with the water company''} (\spair{S07}{P13}); and control over infrastructure, \emph{``I cannot go home and take the pipes apart''} (\spair{S06}{P11}). One proposed a collective route after a closing prompt, \emph{``a fundraiser to buy water filters for people who cannot afford them''} (\spair{S06}{P11}).

Table~\ref{tab:capability} summarizes these pathways, the actor with authority over each, and the constraint that bounded it. These were differently constrained option sets in response to the same recommendation (\textbf{Q6}): some named an immediate next step, others named cost, tenancy, or infrastructural authority as limits, and we do not claim participants carried them out. Understanding what might be done did not establish that a resident could do it, and this is the sense in which interpretation was not enough.
\section{Discussion}

In our study, consequential science communication supported two linked forms of work. Residents first assessed whether evidence produced on one scale warranted a conclusion about a household problem, the work we describe as situated reconciliation, and then considered which response, if any, was feasible under their material and institutional conditions. Situated reconciliation was socially supported in the discussions, but that support did not guarantee a feasible response. The design question therefore shifts from whether a result is readable to whether it can support a warranted household-level judgment and a feasible path forward.

\par \noindent\textbf{Situated reconciliation as cross-scale sensemaking.}
Situated reconciliation concerns whether evidence warrants a situated conclusion, not whether sources agree. It complements report-back, visualization literacy, and source-trust research \cite{hocevar2017,chau2023trustedmessengers}, isolating a question that can remain after a value is legible and a source credible: \emph{what does this evidence warrant about my home?}

Situating the findings against prior visualization research clarifies what the account adds. Research on personal and emotional framing shows that proximity, anthropomorphic marks, and relatable encodings draw people toward data \cite{peck2019,campbell2019,boy2017}. The residents we worked with, however, arrived already invested: the difficulty was not being drawn in but judging whether evidence gathered elsewhere reached their own home. Situated reconciliation names that later difficulty and locates where personal framing stops. In \sid{S08}, for instance, a participant drew reassurance from a citywide view yet held that \emph{``one of those could be my house''} (\spair{S08}{P16}): personal relevance was intact, but the household question remained. Where prior work describes people using orthodox data practices to reach unorthodox conclusions \cite{lee2021viral}, the coverage skepticism we observed differs: in \sid{S05} a participant separated a regulatory minimum from representativeness, and in \sid{S01} the pair questioned where samples had been taken, yet both accepted the reported finding rather than rejecting it. Research on narrative flow in visualization \cite{mckenna2017} helps frame the guided-versus-overview layout preferences we report (\sid{S06}, \sid{S04}) as a matter of pacing and reading experience rather than comprehension alone. Constraints of cost, tenure, and authority have long shaped what communities can act on \cite{aoki2009}; our contribution is to tie them to the evidential-reach requirement, so that communicating what evidence establishes travels with communicating who can act on it. The long partnership also shaped what we could observe: eight sessions with one community let the full, partial, and deferred forms of reconciliation (\sid{S01}, \sid{S06}, \sid{S04}) surface together, a range a single session would be unlikely to show.

Designs for consequential results should therefore communicate more than values and source labels: they should make inferential reach visible, representing each source's scope, method, and limits so residents can relate it to their question.

\par \noindent\textbf{Infographics and evidential judgment.} Situated reconciliation also gives visualization research a concrete account of how particular visual encodings related to the household-level inferences residents drew in discussion. Three choices were consequential in our discussions. Spatial aggregation on the map (\textbf{Q3}) let residents inspect variation across an area but withheld the street- and block-level detail several wanted, so a privacy choice also fixed the scale below which the display could not answer a household question. The sampled ninetieth-percentile representation (\textbf{Q2}) made coverage and representativeness available for scrutiny, as when participants separated a regulatory minimum from a claim about a place they knew; an annotated icon array made the sampled scope legible without casting the report as false. Threshold color (\textbf{Q1}) risked a binary safety reading even after the three-band revision, which could still read as a safety guarantee. Across these cases, the encoding was bound up with which cross-scale inferences residents treated as warranted, yet the probe did not directly encode evidential reach: participants found the display's limits through discussion, not from the representation. We report these as situated observations, not controlled effects, and identify evidential reach as a design requirement we do not yet solve. A direct encoding, which we leave to future work, would show sampling coverage, geographic reach, and uncertainty, and mark the household-level inferences the evidence does not support.

\par \noindent\textbf{Designing for evidential reach and conditional action.} Participants did not simply select a recommended action. They developed conditional plans whose feasibility depended on test results, affordability,
housing arrangements, institutional responsibility, and control over infrastructure. These conditions are what the capability approach calls conversion factors: the personal, social, and environmental circumstances that decide whether a resource becomes something a person can actually use \cite{sen1999}. Here they shape whether an interpreted result can become an achievable response. Actionability is therefore not a property of information alone, but a relationship among an interpreted result, a person's position, a possible response, and the resources and authorities required to pursue it.

This relation suggests a design obligation for consequential science communication. Alongside each possible response, communication systems should make visible:

\begin{itemize}
    \item what the evidence establishes and does not establish;
    \item what additional evidence, such as a household test, could reduce uncertainty;
    \item who is responsible or authorized to act, whether a household, a landlord, a utility, or the city;
    \item what costs, eligibility, and prerequisites a response carries;
    \item what collective or regulatory pathways exist when individual action is insufficient.
\end{itemize}

A filter, for example, reduces exposure while remediation is pending, but it needs a certified cartridge and ongoing replacement, does not replace service-line remediation, and may require a landlord, utility, or agency to pursue. Representing these conditions does not ask a visualization to supply money or authority; it asks the design not to hide those dependencies or imply that a failure to act is an individual failure~\cite{brynjarsdottir2012}.

The evaluated probe did not fully meet this principle. Participants' plans exposed affordability, tenancy, authority, and infrastructure constraints its action content did not adequately represent, and our later inspection found phrasing that could compress a system-level result into a safety claim or attribute variation to a resident's own pipes. These are design reflections, not claims that participants identified every limitation; with the component-level tensions in Table~\ref{fig:components}, they point to a more careful treatment of the probe's thresholds, observations, trends, and response content.

\par \noindent\textbf{Supporting, not replacing, community infrastructure.}
Interpretive accessibility was not a stable property of the display. Interpretation depended on representations, facilitation, prior knowledge, and community support, and some work the probe left unresolved was taken up by a moderator in one documented episode. Evaluating the interface alone would have concealed the explanatory labor that made some information usable.

The community organization was more than a recruitment channel: its testing, contextualizing of results, translation of terms, and connecting of residents to resources formed part of the wider interpretation and action infrastructure. The question is not whether a probe can replace it, but whether it can support it without displacing local judgment or creating uncompensated explanatory labor~\cite{dickinson2019,daepp2023}. We cannot establish organizational sustainability or deployment viability, distinct questions for long-term civic-technology work~\cite{communityclick,communitypulse}.

\par \noindent\textbf{Scope and Limitations.}
This study concerns lead in drinking water, a household-specific, infrastructural, regulated, and politically contested risk. Participants reasoned about de-identified local observations in facilitated groups, not labeled personal results used independently. We evaluated the probe only as a facilitated, on-screen artifact. The moderator prompted engagement, gave residents an open forum to respond, and let us observe how they reasoned, rather than reading the messages for them. Whether the same messages support situated reconciliation when read on their own or delivered in print was not tested, and moving from facilitated screens to standalone or printed materials remains ongoing work. Because the shared view was de-identified, participants reasoned without a household-specific result in front of them, whether or not their own home had been tested, and may have been especially likely to ask whether city or neighborhood evidence applied to their own homes. This privacy-preserving condition is common to aggregate community reporting rather than specific to the probe. The organization's screening-grade protocol governed the testing and the return of the results, and the decisions about the return of the results and the granularity of the map were made with it, informed by community leaders and volunteers. We did not compare this arrangement with personal report-back; combining personal results with community context remains an important future work. The transcripts and quotes we share are de-identified: before release we remove names, addresses, and biographical details that could identify a participant, and the local test data appear only at ward resolution rather than at street addresses. These steps reduce the risk that residual quotes and location cues could be combined to identify a household, though contextual detail in a transcript can still carry some risk. This local authority does not relieve us of the responsibility to study a configuration built on non-returned results, and we do not claim to know every consideration behind that policy. We directed participants with continuing concerns to the organization for follow-up. The study does not establish behavioral change, health benefit, trust changes, equal interpretive access, or increased capacity. Its findings transfer best to settings where aggregate and household-relevant evidence operate at mismatched scales and responses are distributed among actors, such as air-quality reporting, disclosure of housing hazards, and some public-health results.

\section{Conclusion and Future Work}

Consequential science communication reaches people in the middle of decisions about their own homes, and this study shows that making evidence readable is not the same as helping people judge what it establishes for them. Residents had to decide whether a citywide figure, a regulatory sample, or de-identified neighborhood observations could warrant a conclusion about a particular household. We named that judgment situated reconciliation and built a design probe of six question-led infographics to make it observable, tracing when residents treated evidential reach as an explicit object of reasoning and when they did not.

Three commitments follow. First, systems in this space should help people judge evidence across scales, not simply read it, because a value can be legible and its source credible while still failing to answer the question a resident holds about their own home. Second, they should show what the evidence does and does not establish, alongside the conditions that shape any response, so the reader sees not only what to do but what it would take to do it. Third, they should work with the community and institutional infrastructure that already interprets results and connects residents to testing, filters, and referral, rather than shifting that explanatory labor onto the people who sustain it.

As an initial future direction, representing evidential reach directly remains open: our probe surfaced the need and marked what such an encoding must show, and we take displaying coverage, scope, and unsupported inferences as the next step. A second direction concerns the labor this rests on, since much of the interpretive work fell to a community leader and volunteers whose time and expertise are finite. Future systems will need to sustain this work rather than assume it, and doing so without displacing local judgment will continue to demand new design and research approaches for sharing it with the communities that sustain it.

\bibliographystyle{ACM-Reference-Format}
\bibliography{references}

\end{document}